\documentclass[aps,prb,preprint,groupedaddress]{revtex4-2}

\usepackage{graphicx}
\usepackage{epstopdf}   % 自动将 eps 转换为 pdf 格式（用 pdflatex 编译时需要）
\usepackage{subcaption}  % 用于子图
\usepackage{amsmath}

\begin{document}

\title{Tunable Narrowband Terahertz Generation Overcoming the Carrier-Relaxation Limit in Monolayer Hexagonal Boron Nitride}

\author{Jia-Cheng Zhang}
\affiliation{College of Mechanical Engineering, Jiaxing University, Jiaxing 314001, China}

\author{Ling-Jie Lyu}
\email{lingjielv@zjxu.edu.cn}
\affiliation{College of Mechanical Engineering, Jiaxing University, Jiaxing 314001, China}

\date{\today}
\begin{abstract}
In crystals, rapid carrier relaxation balances photocurrent injection within a few $T_1$ and extinguishes the radiation, which has long prevented dense media from exploiting their high carrier density for terahertz (THz) generation. 
Here we show that a small frequency offset $\delta\omega=2\omega_1-\omega_2$ between the two colors removes this limit, establishing a quantitative link between $\delta\omega$ and $T_1$---two factors previously treated independently.
Solving the semiconductor Bloch equations in the Wannier gauge for monolayer hexagonal boron nitride, we find that the frequency offset rotates the interference phase at the beat frequency, so that injection and relaxation never reach balance. 
The resulting emission is a single narrow line locked to $\delta\omega$, continuously tunable over tens of terahertz.
The yield follows a high-pass law and recovers $97.5\%$ of its saturation value already at a $1$-THz frequency offset for $T_1=1$~ps. 
A short $T_1$ is thereby converted from a limitation into an asset: it recycles the photoexcited carriers within a long pulse of moderate intensity and becomes a prerequisite for efficient, nondestructive, quasi-monochromatic emission.
The same mechanism enables coherent control of the THz waveform and yields an all-optical protocol for extracting $T_1$, establishing long-pulse phase modulation as a route to THz generation in crystals.
\end{abstract}

\maketitle

\section{INTRODUCTION}\label{sec1}

Terahertz (THz) radiation bridges the gap between electronics and photonics, with applications ranging from wireless communication and nondestructive imaging to material spectroscopy. Crystalline solids are attractive in this regard: they meet the integrability requirement and offer high carrier densities that support strong light--matter interaction in sub-wavelength volumes \cite{WangYang2017}.
Several mechanisms have been proposed to fill the THz gap, including shift currents, optical rectification, and quantum-interference (QI) injection \cite{VarmaReview2026,LightSciAppl2024}.
In QI injection, a fundamental field at $\omega$ and its second harmonic at $2\omega$ drive an electron to the same conduction-band state via two pathways whose amplitudes interfere and inject a directional photocurrent \cite{Atanasov1996,SipeReview}. This QI injection current was first confirmed in unbiased bulk GaAs \cite{Hache1997}, subsequently detected in the THz domain \cite{Cote1999}, and later extended to anisotropic films \cite{HeBi2S3} and graphene \cite{Sun2011}.
Frequency offset has been used in laser-produced plasmas to tune the THz spectrum \cite{Kostin2014,Zhang2022}, and off-resonant QI current injection has recently been theoretically investigated in monolayer hexagonal boron nitride (hBN) \cite{Mao2024}.
These works establish the QI mechanism across a broad range of materials, yet three gaps remain: the generation mechanism in a given material is often unclear and hard to identify experimentally, the yield remains below application requirements, and sources with wide frequency tunability and waveform control remain scarce.
In addition, the frequency offset and the carrier relaxation time $T_1$ have so far been treated as two independent factors, and whether the former can lift the limit imposed by the latter in a crystal remains an open question.

In a crystal, $T_1$ falls in the same range as the THz period, so it can play a subtle role in the generation mechanism. 
Under steady pumping, injection and relaxation balance within a few $T_1$, so the carrier density becomes stationary, and the radiation dies out. 
Gases rely on extreme peak intensities to overcome the injection--relaxation balance and make up for their low electron density. 
Crystals, with a high carrier density but a low damage threshold, must take a different path.
How to turn fast relaxation from an adversary into an asset is thus the central problem for crystalline THz sources.

To address these questions, we solve the semiconductor Bloch equations (SBEs) in the Wannier gauge for monolayer hBN with two bands and show that two-color excitation with a frequency offset produces bright, near-monochromatic THz emission. 
The emitted center frequency follows the frequency offset $\delta\omega=2\omega_1-\omega_2$ and is continuously tunable over tens of terahertz without significant attenuation at the high-frequency end. 
We identify the short $T_1$ intrinsic to condensed-matter systems as the key factor limiting the zero-frequency-offset yield, and we derive a high-pass scaling law showing that, once $\delta\omega$ is slightly increased, the yield recovers rapidly until saturation is reached.
Snapshots of the conduction-band population reveal that the photoelectrons oscillate at the center frequency of the THz spectrum, directly linking the emitted radiation to a periodically modulated injection current.
The high carrier density and short $T_1$ of the crystal together enable a recycling of photoexcited carriers---electrons relax to the valence band and are re-excited multiple times within one long pump pulse---which gives the scheme a high conversion-efficiency potential for long-pulse, quasi-monochromatic THz generation. 
These results provide a basis both for identifying the THz generation mechanism in crystals and for extracting $T_1$ from the frequency dependence of the emission spectrum, and they point toward desktop, integrable, narrowband THz sources with controllable waveforms.

\section{METHODS}\label{sec2}

We simulate the electron dynamics in monolayer hBN by solving the SBEs in the Wannier gauge \cite{LingJ,Silva,Yupeng}.
Starting from the time-dependent Schr\"{o}dinger equation under the independent-electron and dipole approximations, we derive the semiconductor Bloch equations formulated in the Wannier gauge.
The underlying electronic structure of monolayer hBN is computed with the Vienna Ab initio Simulation Package (VASP) \cite{Kresse}.
On this basis, maximally localized Wannier functions are generated by WANNIER90 \cite{Mostofi}, through which the Hamiltonian is recast in the Wannier representation.
The lowest conduction band and the highest valence band are retained, and the initial density matrix is taken to be the filled valence band.
The equation of motion for the density matrix $\rho^{(W)\boldsymbol{k}_0}$ reads
\begin{equation}
i \frac{\partial \rho^{(W)\boldsymbol{k}_0}}{\partial t} = \left[ H^{(W)\boldsymbol{k}}, \rho^{(W)\boldsymbol{k}_0} \right],
\label{eq:eom}
\end{equation}
where $H^{(W)\boldsymbol{k}}$ represents the Hamiltonian matrix in the Wannier gauge, $\boldsymbol{k}=\boldsymbol{k}_0+\boldsymbol{A}(t)$, with the initial crystal momentum $\boldsymbol{k}_0$ and the vector potential $\boldsymbol{A}(t)$ of the laser field.
Following the approach of previous works \cite{LingJ, Yupeng}, the matrix of the position operator is neglected.
The time evolution is performed with an improved Euler method.

The independent-particle SBEs do not include carrier-carrier or carrier-phonon scattering. 
These processes are incorporated phenomenologically through constant relaxation rates: \(T_1\) accounts for the recovery of band populations, and \(T_2\) accounts for the dephasing of interband coherences. 
This relaxation-time approximation is a standard effective-medium treatment of many-body scattering in the simulations of ultrafast solid-state dynamics.
To incorporate a population relaxation time \(T_1\) and a dephasing time \(T_2\), the density matrix is transformed to the Hamiltonian gauge at each time step \(\delta t\) in the evolution
\begin{equation}
\rho^{(H)\boldsymbol{k}_0} = U^{\boldsymbol{k} \dagger}\rho^{(W)\boldsymbol{k}_0}(\boldsymbol{k}, t)U^{\boldsymbol{k}},
\end{equation}
where \(U^{\boldsymbol{k}}\) is the unitary matrix that diagonalizes \(H^{(W)\boldsymbol{k}}\). The density matrix elements are then updated as follows,
\begin{align}
\rho_{cc}^{(H)\boldsymbol{k}_0}(t+\delta t) &= \rho_{cc}^{(H)\boldsymbol{k}_0}(t) e^{-\delta t/T_1}, \\
\rho_{vv}^{(H)\boldsymbol{k}_0}(t+\delta t) &= \rho_{vv}^{(H)\boldsymbol{k}_0}(t) e^{-\delta t/T_1} + \left(1 - e^{-\delta t/T_1}\right), \\
\rho_{cv}^{(H)\boldsymbol{k}_0}(t+\delta t) &= \rho_{cv}^{(H)\boldsymbol{k}_0}(t) e^{-\delta t/T_2}, \\
\rho_{vc}^{(H)\boldsymbol{k}_0}(t+\delta t) &= \rho_{vc}^{(H)\boldsymbol{k}_0}(t) e^{-\delta t/T_2},
\end{align}
where the subscripts \(c\) and \(v\) denote the conduction and valence bands, respectively.
Throughout this work we use $T_2=20$~fs, and atomic units are used unless indicated.

The time-dependent current becomes
\begin{equation}
\boldsymbol{J}(t) = - \sum_{m,n} \int_{\text{BZ}} \rho_{nm}^{(W)\boldsymbol{k}_0} \boldsymbol{p}_{mn}^{(W)\boldsymbol{k}} \mathrm{d}\boldsymbol{k},
\end{equation}
with the momentum matrix elements $\boldsymbol{p}_{mn}^{(W)\boldsymbol{k}} = \langle \tilde{\phi}_m^{\boldsymbol{k}} | \hat{\boldsymbol{p}} | \tilde{\phi}_n^{\boldsymbol{k}} \rangle$, where \(|\tilde{\phi}_n^{\boldsymbol{k}}\rangle\) denotes the Houston state.
Since the amplitude of the emitted field is proportional to the acceleration of the carriers, we perform a Fourier transform on the time derivative of the current component (e.g., $J_x$) to obtain the spectral intensity
\begin{equation}
S(\omega) = \left| \int_{-\infty}^{\infty} \frac{dJ_x(t)}{dt} e^{i\omega t} \mathrm{d}t \right|^2.
\label{eq:spectrum}
\end{equation}

In the numerical simulations, the driving laser field is a two-color field polarized along the $x$ direction (the zigzag direction)
\begin{equation}
\boldsymbol{F}(t) = f(t) \left[ F_1 \cos(\omega_1 t) + F_2 \cos(\omega_2 t + \varphi) \right] \hat{\mathbf{x}},
\label{eq:field}
\end{equation}
where \(f(t)\) is a trapezoidal envelope featuring a plateau, with both its rising and falling edges consisting of five optical cycles.
The total evolution time is set to \(6\)~ps.
We fix \(\varphi = \pi/2\), and \(\omega_1 = 0.15\)~a.u. which makes \(2\omega_1\) slightly larger than the minimum band gap \(\varepsilon = 0.23\)~a.u.
The second frequency is chosen as \(\omega_2 = 2\omega_1 - \delta\omega\), and $\delta f=\delta\omega/2\pi$ represents a frequency offset in the THz regime.
The two amplitudes are selected as \(F_1 = 7 \times 10^{-4}\)~a.u. and \(F_2 = 2 \times 10^{-5}\)~a.u. to ensure a high contrast of the interference, with a power density \(1.7\times10^{10}\ \mathrm{W\,cm^{-2}}\).
For a wide-band-gap semiconductor, the driving laser used here is of moderate intensity, yet low enough to allow long-pulse pumping.

\section{RESULTS AND DISCUSSION}\label{sec3}

\begin{figure}[htbp]
\centering
\includegraphics[width=8.0cm]{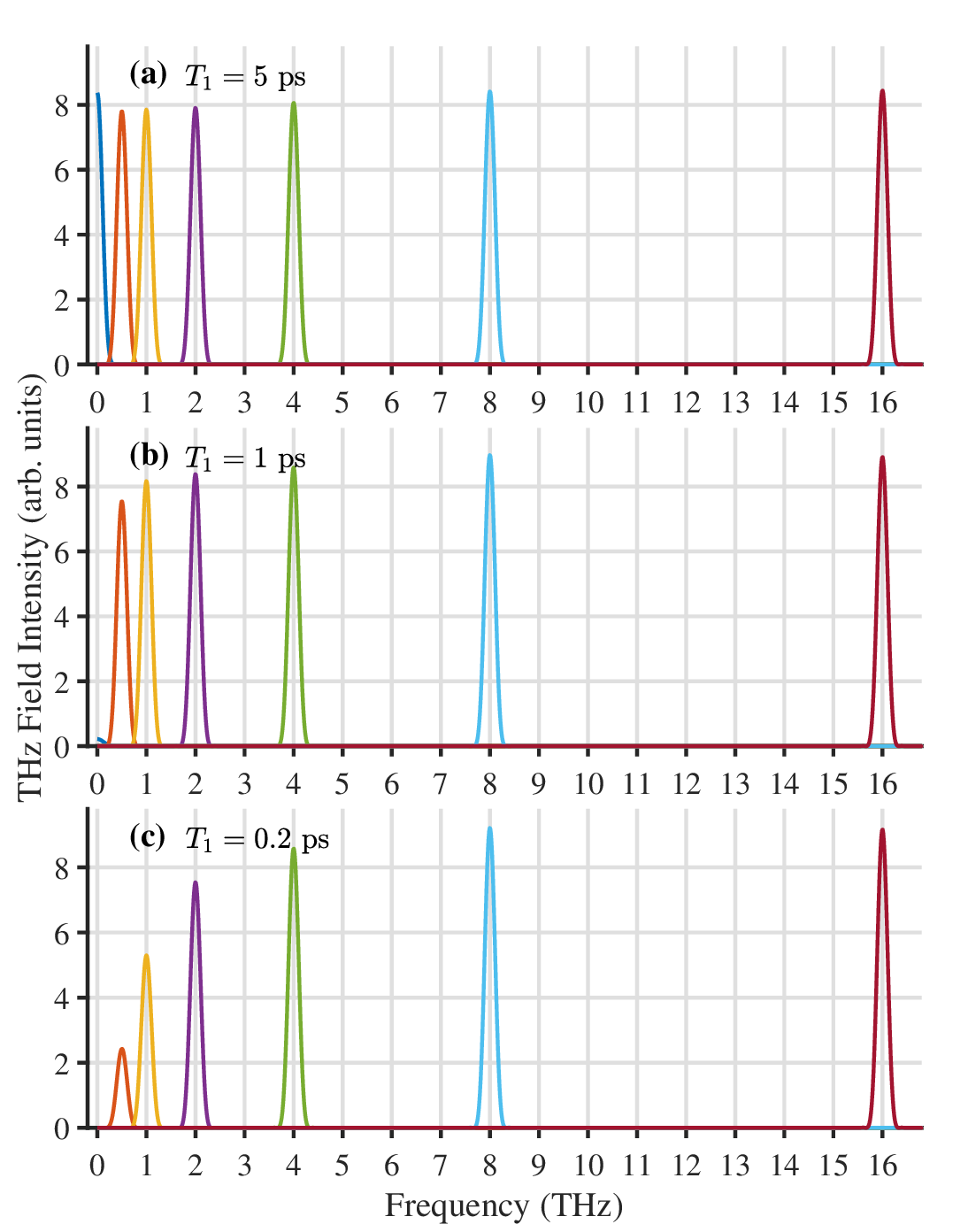}
\caption{
Narrowband THz spectra from monolayer hBN pumped by two-color lasers with different frequency offsets. 
The isolated peaks, from left to right, correspond to 
$\delta f = 0, 0.5, 1, 2, 4, 8$, and $16~\mathrm{THz}$, respectively. 
The center frequency of each spectrum equals its own frequency offset.
$T_1=5$, $1$, and $0.2$~ps in subplots (a), (b), and (c), respectively, and $T_2=20$~fs throughout. }
\label{Fig1}
\end{figure}

Figure~\ref{Fig1}(a) presents the THz spectra generated by two-color fields with different frequency offsets, with $T_1=5$~ps, are plotted on the same axes for direct comparison.
For each frequency offset, the spectrum consists of a single isolated peak whose position coincides with $\delta f$.
The isolated narrow peaks demonstrate the high monochromaticity of the THz emission.

\begin{figure}[htbp]
\centering
\includegraphics[width=8.0cm]{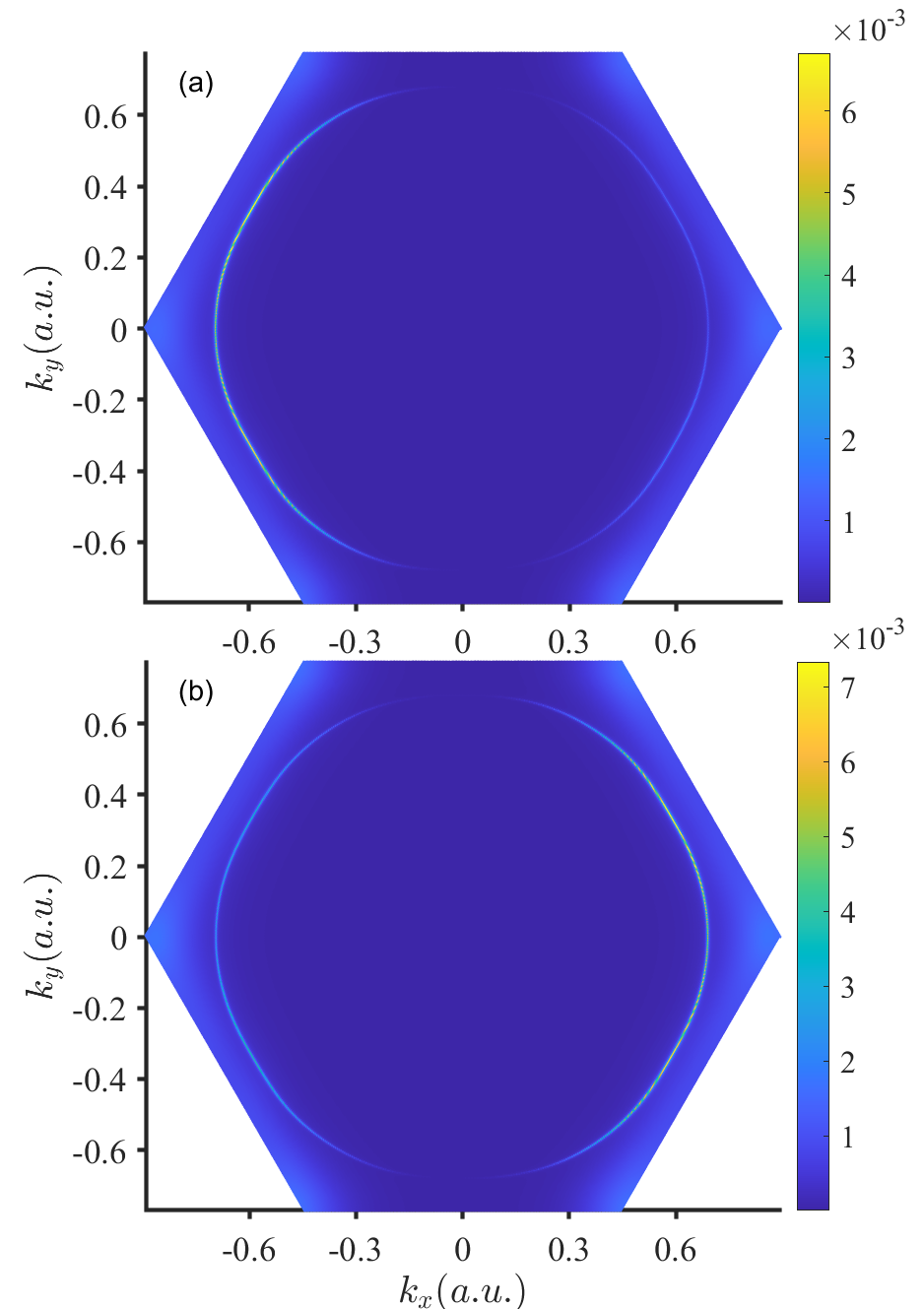}
\caption{Snapshots of the conduction-band electron population at $1/4$ (a) and $3/4$ (b) of a THz period for a frequency offset of $1$~THz with $T_1=0.2$~ps. The electrons exhibit a strongly asymmetric distribution that oscillates at the THz frequency.}
\label{Fig2}
\end{figure}

The origin of the peak at $\delta f$ can be understood from the phase evolution of the two QI pathways.
Within the QI model of photocurrent injection, the interference term of the pump rate is a sinusoidal function of the relative phase between the two-color fields \cite{LingJ, Driel},
\begin{equation}
R=R_0\sin\delta\psi.
\label{eq:rate}
\end{equation}
In our scheme, the frequency offset makes the relative phase no longer constant but time-dependent,
\begin{equation}
\delta\psi=\delta\omega\,t-\varphi.
\label{eq:phase}
\end{equation}
We refer to this phase, which varies at $\delta\omega$, as a phase beat (PB).
The PB does not produce appreciable amplitude modulation, but it periodically modulates the pump rate and the direction of current injection, generating an alternating current.
This is precisely the origin of the THz radiation at $\delta f$.
The population snapshots in Fig.~\ref{Fig2} provide a direct check.
The excited electrons exhibit a pronounced resonant-excitation character, concentrating in an approximately ring-shaped region of the conduction band at the gap energy $\omega_2$, and the distribution is strongly asymmetric.
This asymmetry results from QI between the two transition pathways, namely the absorption of two $\omega_1$ photons and of one $\omega_2$ photon.
In Fig.~\ref{Fig2}(a), the electrons are mainly distributed on the left side, whereas after half a THz period the electrons in Fig.~\ref{Fig2}(b) are mainly distributed on the right side. 
This reversal arises because the interference phase in Eq.~\eqref{eq:phase} accumulates to $\pi$ over half a THz period. 
The electrons remaining on the left side in Fig.~\ref{Fig2}(b) are those that have not yet fully relaxed.

The PB-modulated photocurrent scheme generates THz radiation in the crystal, enabling both wide-range frequency tunability and a substantial enhancement of the THz yield.
However, in the photocurrent scheme without PB modulation, i.e., for $\delta\omega=0$, the THz peak is strongly suppressed when $T_1$ is reduced to $1$~ps [Fig.~\ref{Fig1}(b)] and is almost extinguished when $T_1=0.2$~ps [Fig.~\ref{Fig1}(c)].
This is a key problem limiting THz radiation from dense materials, since a $T_1$ on the order of $1$~ps or shorter is common in crystals.

The semiclassical model shows that the current density contributed by a given electron, $\boldsymbol{j} \propto n\boldsymbol{v}$, is proportional to the carrier density and its group velocity, with the latter approximately time-independent.
The THz field amplitude is therefore proportional to the time derivative of the carrier density, $E_{\mathrm{THz}} \propto dn/dt$, which is governed by both the pumping rate $R$ and relaxation,
\begin{equation}
\frac{dn}{dt} = R- \frac{n}{T_1}.
\label{eq:rateeq}
\end{equation}
Neglecting carrier depletion and setting $\delta\omega=0$, the pump rate is constant, $R=R_0$ (an overall sign is omitted), and
\begin{equation}
n(t) = R_0 T_1(1 - e^{-t/T_1} ), \qquad
E_{\mathrm{THz}} \propto R_0 e^{-t/T_1}.
\label{eq:zerodet}
\end{equation}
When $t\gg T_1$, the relaxation rate equals the pumping rate, injection is balanced by relaxation, and the THz radiation vanishes.
Under steady pumping, radiation occurs only in the initial nonequilibrium stage.
This modeling explains why the THz peak is suppressed in the absence of frequency offset, as observed in Fig.~\ref{Fig1}.

A slight frequency offset breaks this balance: as shown below, it links $\delta\omega$ and $T_1$ into a single dimensionless parameter $\delta\omega T_1$.
When $\delta\omega \neq 0$, solving Eq.~\eqref{eq:rateeq} yields a spectral intensity that resembles a high-pass filter,
\begin{equation}
S(\delta\omega) \propto |E_{\mathrm{THz}}|^2
\propto R_0^2\,\frac{(\delta\omega T_1)^2}{1+(\delta\omega T_1)^2}.
\label{eq:highpass}
\end{equation}
For $\delta\omega T_1\ll1$, the spectral intensity grows quadratically as $(\delta\omega T_1)^2$, and for $\delta\omega T_1\gg1$, it approaches a maximum of $R_0^2$.
According to this equation, when $\delta f = 1~\mathrm{THz}$ ($\delta\omega = 2\pi~\mathrm{THz}$), the spectral intensity reaches $97.5\%$ of its maximum at $T_1 = 1~\mathrm{ps}$ and $61\%$ of its maximum at $T_1 = 0.2~\mathrm{ps}$, consistent with the peak heights in Fig.~\ref{Fig1}.

The above results establish a guiding principle: in the semiclassical photocurrent model, THz intensity is governed by the carrier-density change rate \(dn/dt\), so the practical question is how to maximize this rate under given material and experimental constraints.
In gases, the high damage threshold and long relaxation time permit ultrafast intense pulses.
Their high peak power both provides a large \(dn/dt\) and compensates for the low density, favoring amplitude-modulated schemes. 
Crystals face the opposite constraints because their damage threshold is low and their relaxation is orders of magnitude faster.
As discussed above, fast relaxation quickly balances the pump, so a different strategy is required to exploit the intrinsic advantages of crystals. 
The PB supplies a rapidly varying carrier-density change rate without amplitude modulation, so a long pulse of moderate intensity suffices. 
Fast relaxation does not dilute the radiation. Instead, it replenishes depleted states so that carriers are recycled many times within a single pulse, establishing a long-lived dynamic balance between pumping and relaxation that sustains both the high yield and the monochromaticity. 
Consequently, the density limitation of gas-phase schemes and the relaxation limitation of conventional crystal schemes are simultaneously converted into advantages by the long-pulse, phase-modulated scheme.
Fig.~\ref{Fig1} shows that the high-frequency THz yield increases as \(T_1\) decreases. 
This enhancement becomes more pronounced at higher pump powers and longer pulse durations.

Resonant excitation selects a ring-shaped region of the Brillouin zone where both the excitation efficiency and the group velocity are high, targeting the states that contribute to the current (Fig.~\ref{Fig2}). 
The maximum excitation fraction remains below \(1\%\), so the low damage threshold is respected. 
By contrast, not many electrons are excited near the minimum band gap.
This high excitation selectivity, together with the phase-modulated long-pulse scheme, exploits the potential advantages of crystal-based THz generation.

Another important result is that, in the systems considered here, the THz yield shows no appreciable decay across the THz band. 
It remains essentially unchanged until $\delta f$ reaches $64$~THz. For clarity, the spectra above $16$~THz are not shown. 
This frequency offset is not a frequency detuning, because small frequency shifts of the two-color fields do not significantly affect the light--matter resonance.
Moreover, $\delta f$ remains small compared with the band gap. 
The frequency shifts in the THz range do not exceed the energy spread of the electrons participating in the resonance, so the QI amplitude is essentially preserved. 
In experiments, the spectral broadening of the laser may reduce the THz attenuation caused by frequency offset even further than in our calculations.

More broadly, our scheme provides a new paradigm for coherently tailoring THz waveforms, with near-monochromatic THz generation as a representative special case. 
Because the emitted THz field follows the interference phase in Eq.~\eqref{eq:phase} point by point, the THz waveform is directly mapped to a controllable phase.
Setting $\varphi$ shifts the THz carrier phase. 
Making $\delta\omega$ time-dependent produces chirped narrowband radiation. 
In principle, the scheme can therefore synthesize a THz waveform on demand.

\begin{figure}[htbp]
\centering
\includegraphics[width=11.0cm]{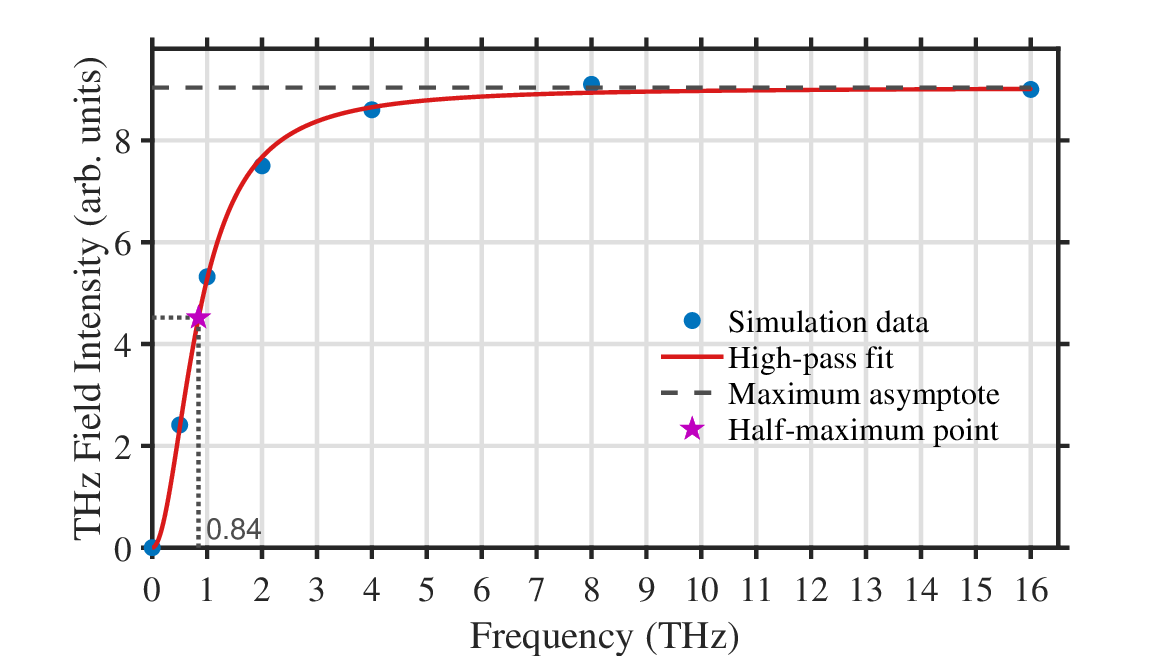}
\caption{Extraction of the hBN relaxation time $T_1$ via a high-pass THz spectral scan for hBN.
The discrete THz intensity values extracted from Fig.~\ref{Fig1}(c) are fitted with Eq.~\eqref{eq:highpass}. 
The half-maximum frequency is $0.84~\mathrm{THz}$, giving $T_1=1/\delta\omega_{1/2}=0.19~\mathrm{ps}$, demonstrating that the high-pass spectral-scan procedure reliably recovers $T_1$ in an all-optical and low-damage manner.
}
\label{Fig3}
\end{figure}

Equation~\eqref{eq:highpass} establishes a direct relation between the THz intensity and the dimensionless product $\delta\omega T_1$. 
This relation suggests that a frequency-offset scan can be used to extract $T_1$ without requiring a separate time-domain measurement. 
In particular, at the frequency offset $\delta f_{1/2} = \delta\omega_{1/2}/2\pi$ where the THz intensity reaches half of its saturation value, Eq.~\eqref{eq:highpass} yields $T_1=1/\delta\omega_{1/2}$. 
This provides a simple route by which $T_1$ can be extracted directly through an all-optical, low-damage approach.
To demonstrate this procedure, we use the numerical simulation results as a practical example.
The discrete THz intensity values are extracted from Fig.~\ref{Fig1}(c) and fitted with Eq.~\eqref{eq:highpass}. 
The frequency at which the intensity reaches half of its saturation value is found to be $0.84~\mathrm{THz}$, as shown in Fig.~\ref{Fig3}. 
Consequently, the relaxation time is obtained as $T_1=0.19~\mathrm{ps}$, which is close to the value of $0.2~\mathrm{ps}$ used in the calculations. 

Unlike a time-resolved measurement, this protocol converts a lifetime into a spectral response and therefore does not require a temporal gate shorter than $T_1$~\cite{Ulbricht2011,Neu2023}.
It is all-optical and contact-free, and it relies on the calibrated frequency offset rather than on additional transport or material parameters~\cite{Parkinson2009}.
Because the excitation remains relatively weak and the required peak intensity is moderate, it can operate as a relatively nondestructive probe.
These features are useful for materials in which the population relaxation is difficult to access directly, such as two-dimensional materials with weak transient signals, short-lived populations, or samples unsuitable for electrical contacts~\cite{Han2020,Cinquanta2023,Gustafson2019}.

Distinguishing the various mechanisms that contribute to THz radiation under two-color excitation is a recognized experimental challenge. 
In ZnSe, the relative contributions of optical rectification, four-wave mixing, and surface depletion fields have been separated through the phase dependence of the emitted THz signal~\cite{cao2024distinguishing}. 
In layered MoS$_2$, wavelength- and polarization-dependent measurements have been used to disentangle resonant and nonresonant optical rectification from transient photocurrent effects~\cite{dhakar2023interplay}. 
These approaches, however, rely on phase, wavelength, or polarization as the discriminating variable and do not directly track the spectral position of the emitted THz radiation. 
A frequency-offset scan provides a complementary and more direct diagnostic: the injection-current contribution in a two-color field is expected to emit at the beat frequency $\delta\omega$~\cite{lu2012}, whereas optical rectification is a broadband difference-frequency process whose spectrum is governed by the pulse envelope rather than by the offset between the two colors~\cite{nahata1996}. 
The frequency-offset dependence therefore yields a distinct signature---a frequency-tracking line for the injection current versus a stationary low-frequency background for optical rectification---that is not captured by phase- or polarization-based discrimination alone.

The monochromaticity and stability of the emitted THz spectrum are determined by the spectral purity and frequency stability of the laser.
In practice, a stable frequency offset can be produced by tilting a nonlinear crystal in the second-harmonic generation stage, by temperature-tuning the nonlinear crystal, or by using an optical parametric amplifier with active phase locking~\cite{DavisOPA}, all of which provide a reliable frequency offset while preserving the phase relation between the two colors.

\begin{figure}[htbp]
\centering
\includegraphics[width=11.0cm]{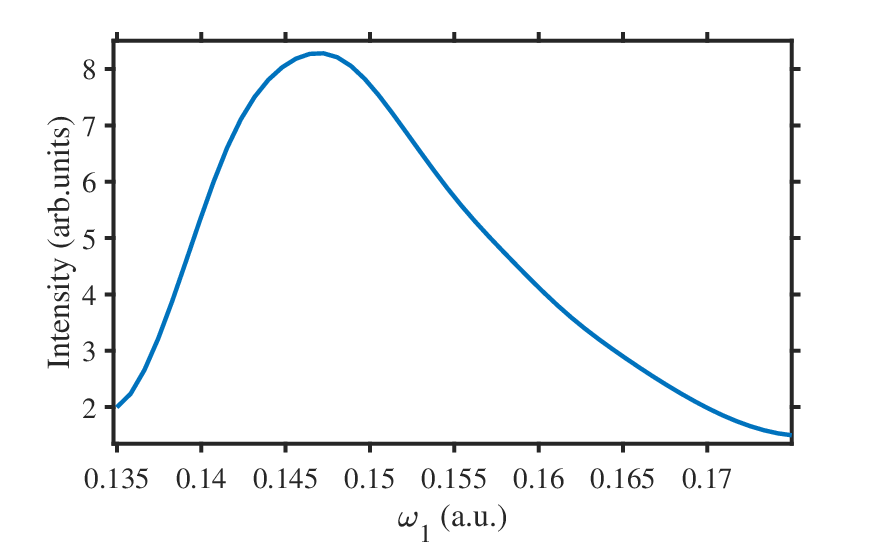}
\caption{Variation of the THz spectral intensity with the driving-laser frequency $\omega_1$ for $\delta f=2$~THz, with the other parameters the same as those in Fig.~\ref{Fig1}(c).}
\label{Fig4}
\end{figure}

In addition, the matching between the laser frequency and the resonant energy levels is an issue that should be considered in experiments.
We calculated how the THz spectral peak varies with the driving-laser frequency $\omega_1$.
The case with $\delta f = 2$~THz is shown in Fig.~\ref{Fig4}, with the other parameters the same as those in Fig.~\ref{Fig1}(c).
The results show a relatively broad window.
As $2\omega_1$ approaches the minimum band gap, the electrons acquire a higher pump rate, but their group velocity (the first derivative of the band energy) decreases.
The value of $0.15$~a.u. is therefore chosen as a compromise between the two.

Several simplifications deserve comment. 
The radiation emitted along the $y$ direction is very weak in the THz range and is therefore neglected, and the THz spectra vary only weakly with the laser polarization angle, so they are not shown. 
As to the coherence time, the yield depends on $T_2$ far more weakly than on $T_1$.
Its main influence appears at large $T_2$, where it induces substantial carrier depletion.
Finally, the independent-particle SBEs neglect the electron--hole attraction, whereas monolayer hBN hosts tightly bound excitons. 
Excitonic effects will renormalize the resonance condition and the pump rate. 
Nevertheless, the mechanism identified here is governed by the competition between the PB-modulated injection and the population relaxation, that is, by $\delta\omega$ and $T_1$, rather than by the microscopic origin of the resonance. 
The frequency-offset locking and the high-pass law are therefore expected to survive, with excitons merely shifting the optimal photon energies below the single-particle gap.

A few features of the calculated spectra are affected by the finite duration of the time evolution. For a finite $T_1$, the near-zero-frequency THz radiation is concentrated in the initial stage of the evolution, so its weight in the total time window decreases as the evolution time lengthens. 
This effect has little influence on the higher-frequency peaks, because those signals are distributed almost uniformly over the entire time interval.
For a long \(T_1\), a longer driving laser is required to reveal the suppression of the THz yield by carrier depletion. In other words, a longer driving laser would suppress the THz spectral peaks, especially the near-zero-frequency radiation such as that shown in Fig.~\ref{Fig1}(a). Consequently, the enhancement effect of our scheme would be more pronounced, particularly for shorter \(T_1\).
In addition, although our Hanning window is normalized, signals concentrated at the two ends of the time window are somewhat suppressed by the Hanning window.
All of the above features may cause the numerical results to deviate from the model and may also cause the $T_1$ extracted in Fig.~\ref{Fig3} to deviate from its true value.

\section{CONCLUSION}\label{sec4}

In summary, the short carrier relaxation time $T_1$ of crystals suppresses QI-based THz generation under steady pumping, because injection and relaxation balance and the radiating current dies out within a few $T_1$. 
We have shown that a small frequency offset between the two components of a resonant two-color field removes this bottleneck.
Solving the semiconductor Bloch equations in the Wannier gauge for monolayer hBN, we find a near-monochromatic emission peak locked to the frequency offset $\delta\omega=2\omega_1-\omega_2$, tunable over tens of terahertz without appreciable attenuation at the high-frequency end. 
The yield follows the high-pass law---a $1$-THz frequency offset recovers $97.5\%$ of the saturation value for $T_1=1$~ps. 
Snapshots of the conduction-band population reveal a strongly asymmetric, ring-like distribution that reverses every half beat period, directly evidencing a periodically modulated injection current.
Fast relaxation thus becomes an asset: photoexcited carriers are recycled many times within one long, moderate-intensity pulse, enabling efficient, nondestructive, quasi-monochromatic emission whose waveform follows the optical phase. 
More broadly, the scheme provides a new paradigm for coherently tailoring THz waveforms, with near-monochromatic generation as a representative case. 
The frequency-offset scan also provides a complementary and more direct diagnostic of the generation mechanism in crystals. 
Moreover, the high-pass law yields an all-optical, contact-free, and low-damage $T_1$ probe. 
These results establish long-pulse phase modulation as a route to tunable THz generation in crystals via coherent control of carrier dynamics, pointing toward integrable, waveform-controllable narrowband THz sources.

\begin{acknowledgments}
We sincerely thank Prof. Xue-Bin Bian for his support and collaboration over the years. 
This work is supported by the National Natural Science Foundation of China (Grant No.~12204492).
\end{acknowledgments}

\end{document}